\documentclass[10pt]{article}
\usepackage[preprint]{tmlr}
\usepackage[utf8]{inputenc}
\usepackage{amsmath,amssymb}
\usepackage{booktabs,tabularx,array}
\usepackage{graphicx}
\usepackage{float}
\usepackage{longtable}
\usepackage[hidelinks,pdftitle={LR-AI: Evaluating an End-to-End LLM Pipeline from Search to Reading List for Systematic Reviews},pdfauthor={Yazan Alnakri, Osama Orabi, Roukaya Mohammed, Mouhib Alnoukari}]{hyperref}
\usepackage{url}
\newcolumntype{Y}{>{\raggedright\arraybackslash}X}
\newcommand{\core}{\texttt{core}}
\newcommand{\skim}{\texttt{skim}}
\newcommand{\exclude}{\texttt{exclude}}

\newif\ifdraftnums
\draftnumsfalse 

\title{LR-AI: Evaluating an End-to-End LLM Pipeline from Search to Reading List for Systematic Reviews}
\author{%
\begin{minipage}{\textwidth}
\centering
\begin{tabular}{@{}ccc@{}}
\textbf{Yazan Alnakri\textsuperscript{1}} &
\textbf{Osama Orabi\textsuperscript{1,2}} &
\textbf{Roukaya Mohammed\textsuperscript{1}} \\
{\normalfont\footnotesize\href{mailto:y.alnakri@innopolis.university}{\texttt{y.alnakri@innopolis.university}}} &
{\normalfont\footnotesize\href{mailto:o.orabi@innopolis.university}{\texttt{o.orabi@innopolis.university}}} &
{\normalfont\footnotesize\href{mailto:r.mohammed@innopolis.university}{\texttt{r.mohammed@innopolis.university}}} \\
{\normalfont\footnotesize\href{https://orcid.org/0009-0004-3990-5090}{ORCID: 0009-0004-3990-5090}} &
{\normalfont\footnotesize\href{https://orcid.org/0009-0000-0028-315X}{ORCID: 0009-0000-0028-315X}} &
{\normalfont\footnotesize\href{https://orcid.org/0009-0001-1147-4506}{ORCID: 0009-0001-1147-4506}}
\end{tabular}\\[0.6em]
\begin{tabular}{@{}c@{}}
\textbf{Mouhib Alnoukari\textsuperscript{3}} \\
{\normalfont\footnotesize\href{mailto:mouhib.alnoukari@spu.edu.sy}{\texttt{mouhib.alnoukari@spu.edu.sy}}} \\
{\normalfont\footnotesize\href{https://orcid.org/0000-0002-3982-2074}{ORCID: 0000-0002-3982-2074}}
\end{tabular}\\[0.7em]
\normalfont\small
\textsuperscript{1}Laboratory for Robotics and Artificial Intelligence, Innopolis University, 420500 Innopolis, Russia\\[0.3em]
\textsuperscript{2}Moscow Independent Research Institute of Artificial Intelligence (MIRAI), 117218 Moscow, Russia\\[0.3em]
\textsuperscript{3}Syrian Private University, Damascus, Syria
\end{minipage}%
}

\begin{document}
\maketitle
\ifdraftnums\noindent{\small\textbf{Draft numbers.} Numbers marked \dag{} will be replaced by a later rerun.}\par\fi

\begin{abstract}
Searching and screening procedures in a systematic review can take hundreds of person-hours. Most evaluations of large language models (LLMs) for this work test screening on a fixed set of papers, not the whole path from a research question to a reading list. We present \mbox{LR-AI}, an open pipeline that starts from a review's topic and, if any, its questions and eligibility criteria, and writes its own search queries. It searches scholarly databases, screens papers with an LLM, follows references and citing papers, and returns a ranked reading list of at most 300 papers. We evaluate it against five published reviews in cybersecurity, software engineering, medicine, psychiatry and neuroscience, using the 475 studies their authors included as the answer key. LR-AI finds 92\% of these studies and places 66\% in its lists, against 39\% for a weak baseline that ranks the database results without LLM screening or citation searching, in lists capped at the same length. The screener keeps 93\% of the included studies it sees, and most other losses come from two adjustable settings, a keyword filter on papers found through citations and the list cap. Across nine model settings screening the same papers, more capable models tended to keep a higher share of the selected reference papers in their lists, and the weakest kept the fewest. Repeated screens agree closely (mean pairwise $\kappa$ of 0.79--0.87), and prior-knowledge checks show no consistent additional advantage from recalling the reviews.
\end{abstract}

\section{Introduction}
\label{sec:introduction}
Before the authors of a systematic review read a single study in full, they must find the studies to read. They turn a research question into search queries, collect candidate papers from scholarly databases, remove duplicates and screen titles and abstracts against eligibility criteria \citep{prisma}. They then extend the set by following the references of retained papers (backward citation searching) and the papers that cite them (forward citation searching) \citep{citationchaser,paperfetcher}. For the five reviews we study, this screening alone involved 44,175 records, and screening work on thousands to tens of thousands of articles can take hundreds of person-hours \citep{howard2020swift}. The steps are also coupled: a screening decision determines not only what a researcher reads but also which papers seed the next round of discovery \citep{hunt}.

Large language models (LLMs) can assist query preparation \citep{wang2023boolean,wang2025reassessing}, interpretation of criteria \citep{akinseloyin2024qa,cao2025prompt}, title-and-abstract screening \citep{oami,sciurti,delgadochaves2025transforming} and reading notes \citep{gartlehner2024extraction}, and integrated evidence-synthesis systems combine several of these stages \citep{ottosr,trialmind,lumen}. Most of these evaluations hand the model a fixed set of candidates, often the records the original review retrieved, and score how well it labels them. Systems that search for themselves have been tested in one field or on a single review, and few evaluate citation searching against a published review's included studies \citep{trialmind,lumen,hunt}. Whether an LLM workflow can start from a review's question and criteria, find the studies across fields and return a list that a researcher can read and trust remains open.

\begin{figure}[!htb]
\centering
\includegraphics[width=0.8\linewidth]{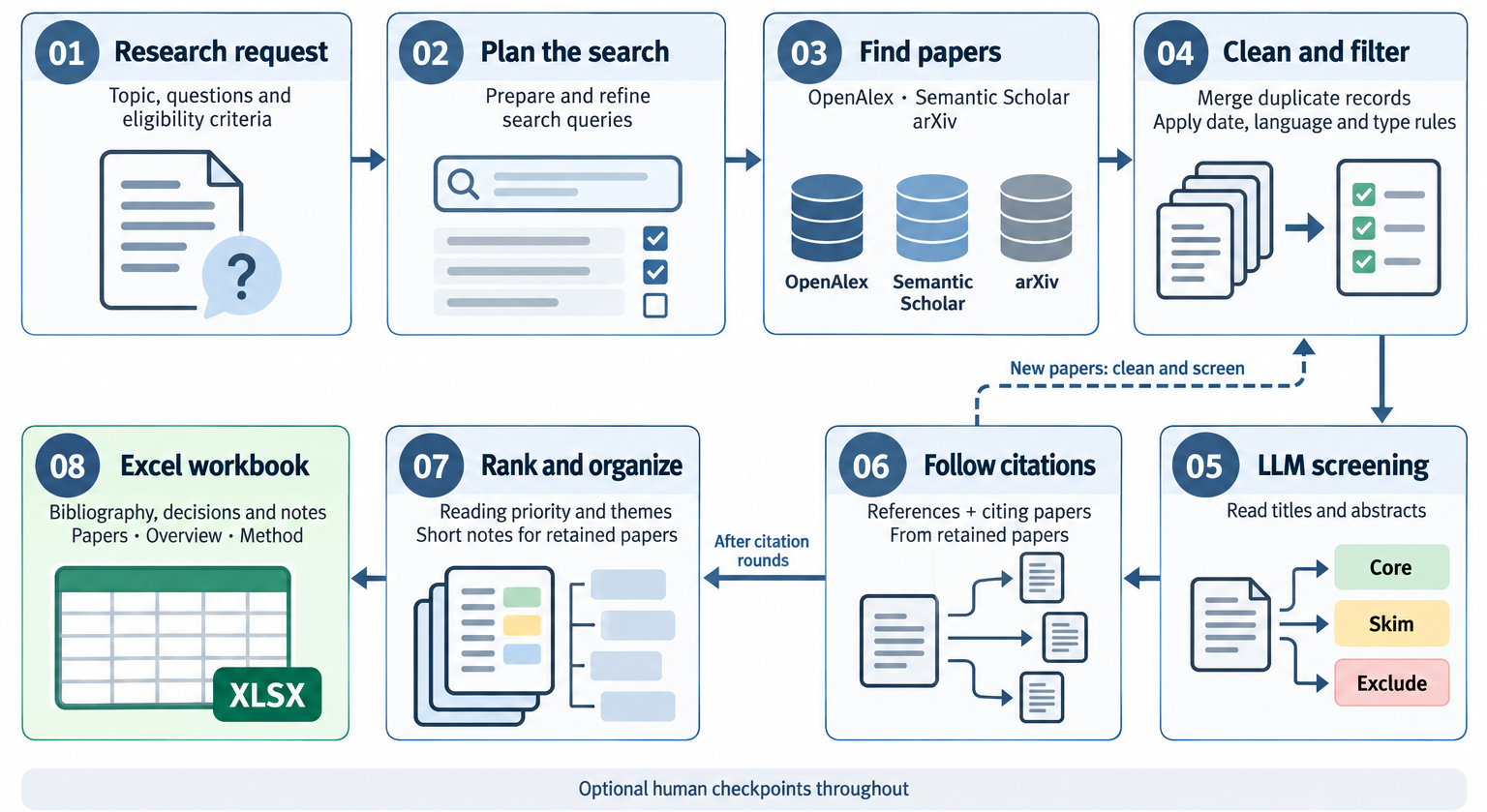}
\caption{Overview of LR-AI. Numbered steps lead from a research request to a ranked reading list and an Excel workbook, and papers found through citations return to filtering and screening. This paper evaluates the steps up to the reading list.}
\label{fig:graphical-abstract}
\end{figure}

Our pipeline, LR-AI, takes a review's topic and, if any, its questions and eligibility criteria. It searches scholarly databases, screens titles and abstracts with an LLM, extends the set by backward and forward citation searching and returns a ranked reading list (Figure~\ref{fig:graphical-abstract}). Every search, filter and screening decision is saved, so each missed study can be traced to the stage that lost it.

We test LR-AI in two ways. In a complete discovery run, it searches for papers before judging them, so database coverage, query wording, search limits, service failures and filtering rules all shape what is found. In a screening-only test, every model judges the same fixed set of papers, which isolates screening decisions from differences in retrieval. Running both keeps a retrieval failure from being mistaken for a screening error. Because a researcher can read only so many papers, we cap each reading list at 300 and report recovery together with list size.

We evaluate LR-AI against five published reviews in cybersecurity, software engineering, medicine, psychiatry and neuroscience. The 475 studies their authors finally included, which we call \emph{reference papers}, serve as the answer key. Our contributions are:
\begin{itemize}
\item \textbf{End-to-end recovery without the review's own search results.} With queries that LR-AI writes itself from the protocol, it finds 92\% of the reference papers and places 66\% in reading lists of at most 300 papers (77\% without Empl, our development case). A weak search-only baseline, with no LLM screening or citation searching, places 39\% at the same list length but holds 75\% without a cap, so the main gain is ranking under a cap, not discovery.
\item \textbf{A stage-by-stage account of losses.} Few reference papers are lost to search, the screener keeps 93\% of those it sees, and most other losses come from two adjustable settings: a keyword filter on snowballed papers and the list cap.
\item \textbf{A model comparison.} On a fixed sample, more capable models kept a higher share of the 39 selected targets ($\rho=0.90$), but not clearly of all 50 reference papers ($\rho=0.42$). In complete runs the screening model matters more: replacing Haiku with Sonnet on the same search results kept 26 more reference papers on one review.
\item \textbf{Checks of stability and prior knowledge.} Repeated screens agree closely (mean pairwise $\kappa$ of \mbox{0.79--0.87}), and an older/newer-model comparison shows no clear advantage from prior knowledge of the reviews.
\end{itemize}

Our evaluation covers search and title-and-abstract screening, not full-text review, and counts success as reference papers that reach the reading list. The original authors decided after reading full texts, so some reference papers cannot be recognized from an abstract. Conversely, LR-AI's lists contain many papers outside the reference set. Some may be relevant, because citation overlap is an incomplete measure of relevance \citep{rethinking}, but we have not assessed their eligibility, so we do not report precision. We suspect that this measure understates the usefulness of the lists, and a human study could examine it further. The lists are therefore candidates, and final inclusion is the researchers' decision \citep{prisma}.

\section{Related work}
\label{sec:related}
Research on review automation addresses three linked tasks: finding candidate papers, screening them against eligibility criteria and checking whether useful evidence survives the process. We discuss these tasks before explaining how LR-AI brings them together.

LLMs can help turn research questions into database queries. \citet{wang2023boolean,wang2025reassessing} evaluate Boolean queries, which combine terms with AND or OR, and show that model and prompt choices affect the balance between finding relevant papers and retrieving irrelevant ones. LitSearch tests retrieval using manually checked search questions \citep{ajith2024litsearch}. PaSa uses an LLM agent to search, read and select papers \citep{pasa}, while LitLLMs finds and ranks related papers from a supplied abstract before generating review text \citep{litllms}. These tasks target useful references for a request, rather than a published review's complete included set.

Citation searching expands a collection backward through references and forward through citing papers. Citationchaser and Paperfetcher automate these searches \citep{citationchaser,paperfetcher}, while litstudy supports analysis of publication details and citation networks \citep{litstudy}. These capabilities therefore predate LLM review pipelines.

ASReview LAB v.2 uses active learning: a model learns from researchers' labels to choose which papers to show next \citep{asreview}. LR-AI instead asks an existing LLM to apply written eligibility criteria without training it for each review. Related approaches turn criteria into questions or provide reusable screening prompts \citep{akinseloyin2024qa,cao2025prompt}.

Screening studies compare models on recovery, workload, cost and consistency \citep{oami,sciurti}. Newer models bring little overall benefit in one software-engineering benchmark, where differences between reviews exceed those between models \citep{huotala2026stalled}. Other work combines decisions from multiple models or from models and humans \citep{sanghera2025ensembles}. Repeated runs can disagree about individual papers despite similar overall results \citep{figalova2026evaluating}, and the information supplied about each paper also affects performance \citep{hida2026variability}. LR-AI examines these choices within a workflow where screening influences later citation searches.

Several tools already connect query preparation, selection and analysis \citep{alshami,gptlab,litpilot}. ReviewGenie automates retrieval through abstract screening, leaving search specification and final full-text decisions to researchers \citep{reviewgenie}. ProfOlaf and MapwiseFox combine citation searching with researcher involvement \citep{profolaf,mapwisefox}. CoSLR requires human validation checkpoints \citep{coslr}, while SWARM-SLR AIssistant reports first-stage integration and proposes a shared tool registry \citep{swarm}.

Other systems also extract and combine study findings. otto-SR evaluates screening and extraction and reproduces and updates Cochrane reviews \citep{ottosr}. TrialMind evaluates clinical search, screening, extraction and synthesis \citep{trialmind}. LUMEN reports costs by stage and compares screening and extraction designs in a review and meta-analysis pipeline \citep{lumen}. LR-AI's evaluation ends with a candidate reading list.

Published reviews provide a check on what workflows find. \citet{chen2025selection} compare automated and researcher-assisted approaches against three diabetic-retinopathy reviews. \citet{hunt} combine database, citation and meaning-based searches with human screening, active learning and an LLM quality check. Both study discovery as well as screening.

Datasets support complementary evaluations. SYNERGY supplies records labeled by original review inclusion \citep{synergy}. CSMeD documents missing information and overlap between screening datasets, including the same reviews appearing in training and test sets \citep{csmed}. SciLitBench links abstract screening, full-text screening and extraction \citep{zabaleta2026scilitbench}. MetaSyn separates retrieval from later selection losses in a fixed PubMed-based collection, scoring only the included papers it could link to PubMed \citep{metasyn}.

LLM4SCREENLIT warns that high overall accuracy can hide missed eligible studies \citep{madeyski2026screenlit}. Final review labels also differ from abstract-stage judgments: a paper excluded after full-text review may still have deserved further reading. Separately, \citet{rethinking} question ordinary citation lists as evaluation targets using model-rated topical relevance and co-authorship analysis. That study does not establish the eligibility of additional systematic-review candidates, which needs separate assessment here.

Prior knowledge is another concern. \citet{algaba2025large} find that models recommending references from stored knowledge favor highly cited papers more than human citation lists do. LitLLMs uses a protocol for testing on newly published papers to address possible prior exposure \citep{litllms}. Our older/newer-model comparison and title probes examine this possibility under the stated publication-date assumptions.

LR-AI builds on these methods to trace losses from search, screening, citation filters and the reading-list limit. We compare our own settings and models, without claiming superior performance over complete systems that we have not directly benchmarked.

\section{How LR-AI works}
\label{sec:method}
\subsection{Inputs, outputs and records}
A run starts from what a review team would write in its protocol: a topic, research questions, inclusion and exclusion criteria, a publication-date limit and supplied or generated search queries. LR-AI searches OpenAlex, Semantic Scholar and arXiv, removes duplicate records and applies rule-based filters (Section~\ref{sec:filters}). An LLM then screens each remaining paper's title and abstract against the criteria. LR-AI follows the references and citing papers of the papers it keeps and ranks the result into a reading list (Figure~\ref{fig:graphical-abstract}). We wanted every absence from the list to be explainable, so for each paper that does not reach it, LR-AI keeps what removed it, either a filter or the LLM's decision with its short reason.

Throughout the run, each paper is stored as a \emph{record} with the details that the filters and the LLM need: title, authors, abstract, publication date, venue, language, publication type and identifiers such as the DOI. As the run proceeds, LR-AI adds where the paper was found, which filters it passed, how it was screened and by which LLM.

The screening LLM can be called through the provider's API or through an agent application such as Claude Code, which reads a file of papers and writes the LLM's answers to a result file. We call this surrounding software the \emph{runtime}. In both cases we use the LLM as released, with no training for the review. Section~\ref{sec:experiments} lists the runtime of each experiment.

\subsection{Searching the databases}
Searching starts from two kinds of query. \emph{Seed} queries describe the topic in plain language and return a first set of candidate papers. Their titles suggest terms for the second kind, Boolean queries that combine terms with AND and OR. Both kinds are saved in the run's configuration file, so anyone can inspect and repeat the search. LR-AI translates each query into the request format of each database and caps the number of results per query. Because the databases differ in syntax, ranking and coverage, the same query returns different papers from each.

\paragraph{Writing the queries.} The queries need not come from a person. In our evaluation, a query-writing step of LR-AI produces them from the review's protocol. One fresh language-model subagent reads the seed-search instructions and the protocol and writes ten seed queries. After the seed search, a second reads the database-search and screening instructions, the protocol and the titles of up to 30 seed papers, and writes seven Boolean queries and the keyword rule for citation searching (Section~\ref{sec:filters}). Both are instructed to use only the designated files and not to use web or scholarly-search tools. Each run saves their outputs and transcripts, and the queries are frozen after this one pass.

A search does not always complete in one go. Databases limit request rates and sometimes interrupt a query, and a later attempt may use other databases or result limits. LR-AI therefore searches in passes and records, for each pass, which databases answered and which requests failed. The final collection combines the successful responses, and Appendix~\ref{app:implementation} lists the passes of each evaluated run.

\subsection{Removing duplicates and applying filters}
\label{sec:filters}
\paragraph{Duplicates.} The databases often return the same paper, sometimes as both a preprint and a journal version. We merge two records when they share an identifier such as a DOI. We also merge records with matching or near-identical titles. Titles are compared after case and punctuation are removed, and are near-identical at a similarity of at least 93\%. The publication years of the two records must also differ by at most one, when both are known. Fuzzy title matching rejects titles that differ in a number, as in ``Part~I'' and ``Part~II''. Appendix~\ref{app:implementation} gives the title-length and matching conditions. The merged record fills missing fields from the other records and keeps every route by which the paper was found.

\paragraph{Filters.} Rule-based filters remove papers by publication date, language, publication type or required keywords. Only the rules enabled for the run apply, and judging a paper against the review criteria is left to the LLM.

\paragraph{Citation rules.} Following citations can drift into unrelated fields, so papers found this way must also match a topic keyword rule. A paper is also removed when its only route into the collection runs through a paper that fails the date or another rule. A run can additionally require a minimum number of papers that pass the rule-based filters and link to a candidate. Appendix~\ref{app:implementation} gives the exact settings and how missing metadata are treated.

\paragraph{Blocking the target review.} When LR-AI is evaluated against a published review, we block that review by DOI and exact title. Otherwise its bibliography would lead straight to the reference papers.

\subsection{Screening titles and abstracts}
\label{sec:screening}
\paragraph{Batches.} LR-AI sends papers to the LLM in small batches, 25 per batch in our runs. Each batch opens with the topic, questions and criteria, followed by each paper's identifier, title, metadata and abstract. We instruct the LLM to judge from this information alone, without browsing or guessing missing details. For each paper it returns a label, a short reason, a relevance score between 0 and 1 and a brief summary of the abstract.

\paragraph{Labels.} We use three labels rather than a yes-or-no decision, because a reading list has room for papers that are only partly relevant. \core{} marks a direct match to the review's scope, \skim{} a paper that may be useful or relates to the topic indirectly, and \exclude{} a paper that does not fit. Core and skim papers are kept. The relevance score is used only to order the list (Section~\ref{sec:ranking}). It is the LLM's own judgment, not a calibrated probability.

\paragraph{Checking answers.} LLM answers are not always usable. A paper can be skipped, an identifier mistyped or the format broken. LR-AI checks each answer before attaching it to its record. A paper without a valid answer is marked as unanswered and can be screened again, so a failed answer never counts as an exclusion.

\subsection{Finding more papers through citations}
After the first screening, LR-AI looks for papers that the database search missed by following citations. It starts from a set of kept papers, the \emph{citation frontier}, and collects both their references and the papers that cite them, up to a limit per paper. The run decides which labels enter the frontier: core only, or core and skim. Our main runs use core and skim. Each new candidate is stored with its \emph{parent}, the frontier paper that led to it, and the direction of the link. The new candidates are then merged, filtered and screened like the first set (Sections~\ref{sec:filters}--\ref{sec:screening}), and the papers kept can start another round if the run allows one.

This design ties screening to discovery. When the LLM excludes a paper that should have been kept, LR-AI does not follow that paper's references and citing papers, so papers reachable only through it are lost. Screening the same collection again with another LLM changes the decisions but cannot bring those papers back. We therefore evaluate complete discovery runs separately from screening on a fixed set of papers (Section~\ref{sec:experiments}).

\subsection{Ranking the reading list}
\label{sec:ranking}
Even after screening, a review can keep hundreds of papers, so LR-AI ranks them and cuts the list at $B=300$. The default order uses the citation links recorded during the search, so we call it the \emph{links} order. It puts core papers before skim papers. Within each label, it prefers papers reached from more distinct kept parents, on the view that a paper several relevant papers point to is more likely to matter, and then papers with a higher relevance score. Record identifiers break the remaining ties. Because the links are already saved, ranking needs no new queries. The alternative \emph{relevance} order skips the parent count. It ranks core papers before skim papers, then by the LLM's relevance score, with record identifiers again breaking ties. Papers below the cut keep their screening labels, and shorter lists are unchanged.

\section{Evaluation setup}
\label{sec:experiments}
\label{sec:task}
We evaluate LR-AI in four experiments and two supporting checks. E1 runs the complete workflow on all five reviews, and E2 varies the search settings on one of them. E3 and E4 screen a fixed set of papers, so differences between their conditions come from screening alone. The supporting checks test whether knowledge of a review explains the results (older and newer models, title probes) and how many tokens screening uses (counts from saved transcripts and logs).

\subsection{Reviews and reference papers}
We use five published reviews from different fields: digital twins in cybersecurity \citep{empl}, microservices testing \citep{ponce}, hair glucocorticoids and obesity \citep{vdvalk}, long-term outcomes of cognitive behavioral therapy \citep{vandis} and the rodent object-in-context task \citep{sep}. We refer to each by its first author's surname. Table~\ref{tab:cases} gives the number of included studies and the latest publication date allowed in each run. The included studies, our reference papers, come from the authors' data for Empl, from the replication package for Ponce and from the SYNERGY collections for the other three reviews \citep{synergy}. All three sources record final decisions made after full-text reading.

\begin{table}[htbp]
\caption{Review cases and cutoff dates. Ponce's year-end cutoff and reconstructed criteria are our approximations, not a verified reproduction of its search protocol.}
\label{tab:cases}
\centering
\begin{tabularx}{\linewidth}{@{}YrlY@{}}
\toprule
Case & Included & Cutoff & Criteria/key provenance \\
\midrule
Empl & 200 & 2024-01-31 & Author data \\
Ponce & 74 & 2024-12-31 & Replication data, reconstructed criteria \\
van der Valk & 89 & 2020-11-16 & SYNERGY, published criteria \\
van Dis & 72 & 2019-01-31 & SYNERGY, published criteria \\
Sep & 40 & 2020-05-25 & SYNERGY, published criteria \\
\bottomrule
\end{tabularx}
\end{table}

Three cases need a note. We did not have Ponce's full criteria, so we reconstructed them from its abstract and package descriptions. Sep replaced a planned case whose identifiers could not be matched reliably, and one of its included records has no title but stays in the denominator. Empl's answer key has 201 included rows, which correspond to 200 distinct papers under our matching rules.

Empl was also our development case. The E2 search profiles and the E3 and E4 samples come from its development runs, whose citation searches started from 1,200 decisions made with an earlier prompt. The links order was selected on development runs of the same five review topics. The E1 results for all five reviews, Empl included, come from separate runs that use none of those decisions.

\subsection{Measures}
We count reference papers at three points in a run. A reference paper is \emph{found} if any search or citation step returns it, \emph{kept} if it passes the filters and the LLM labels it core or skim, and \emph{listed} if it is kept and falls within the reading-list cap $B$. For review $q$ with reference papers $R_q$, found records $C_q$, kept records $K_q$ and reading list $L_q(B)$,
\begin{equation}
 r_{\mathrm{found}}=\frac{|R_q\cap C_q|}{|R_q|},\qquad
 r_{\mathrm{kept}}=\frac{|R_q\cap K_q|}{|R_q|},\qquad
 r_B=\frac{|R_q\cap L_q(B)|}{|R_q|}.
\label{eq:recovery}
\end{equation}
All three divide by the review's included-study count, so they show how many reference papers survive each stage. Pooled percentages sum the counts over the five reviews, so larger reviews weigh more. The \emph{hit rate}, $|R_q\cap L_q(B)|/|L_q(B)|$, is instead the share of the list made up of reference papers. It is not precision. A paper outside the reference set may still be eligible, since a published review need not include every relevant study, and we have not judged these papers' eligibility independently.

The saved records also show where each missed reference paper was lost: it was never found, removed by a filter, excluded by the LLM, left unanswered, or ranked below the cap. This locates the loss in the run we observed. Changing one stage in a rerun can alter what later stages see, so the trace does not predict what such a rerun would find.

Agreement between two screening runs is measured with Cohen's $\kappa$ on the binary decision to keep (core or skim) or exclude a paper. A $\kappa$ of one means perfect agreement, and zero means no more agreement than chance would give. Paired comparisons use only papers answered in both screening runs.

\subsection{Experiments}
\label{sec:experiment-details}
\paragraph{E1: complete discovery.}\label{exp:e1} We run the full workflow once on each review, from its protocol, with LLM-written queries. The query-writing step (Section~\ref{sec:method}) writes each review's ten seed queries, seven Boolean queries and keyword rule. The answer keys stay outside the run folders until the run has finished, and the fresh query-writing subagents receive no answer-key papers. Queries are frozen before recovery is measured. The runs use the wide search profile (Table~\ref{tab:parameters}), followed by one round of backward and forward citation searching from the kept papers. OpenAlex and arXiv supply the database results, because Semantic Scholar rejected our unauthenticated requests. Each review has its own keyword rule for papers found through citations, and the review itself is blocked (Section~\ref{sec:filters}). Claude Sonnet 5.5 agents screen the papers in batches of at most 25. Appendix~\ref{app:implementation} gives the query counts, result limits, source history and filter settings, and Section~\ref{res:screenmodel} compares Haiku 5.5 screening on three of the reviews.

\paragraph{Baseline.}\label{exp:baseline} For comparison, we rank the papers that pass the filters after the database search, with no LLM screening and no citation search. The first order sorts them by the number of queries that returned them and then by citation count, and the second by citation count, breaking ties by query count and then record identifier. Both are cut at the same caps as LR-AI's lists. The baseline uses the same queries, databases and filters as E1, so it compares their combined effect at a given list length.

\paragraph{E2: search profiles.}\label{exp:e2} On Empl, we compare two search profiles, which are bundles of search settings (Table~\ref{tab:parameters}). The standard profile takes up to 100 results per query and database, follows up to 200 references and 50 citing papers per paper, and expands from every paper not excluded. The wide profile takes up to 3,000 results, follows all references and up to 200 citing papers, and expands only from kept papers. Because several settings change at once, the comparison is between whole profiles, not single settings. Both profiles come from the development runs, and E1 has its own queries, so the wide column is not the E1 Empl run.

\paragraph{E3: models, runtime and reasoning effort.}\label{exp:e3}
\label{sec:e3}
E3 isolates screening: every condition screens the same fixed sample of 250 papers, drawn from the collection of our wide Empl development run (database search plus one round of citation searching, after filtering). The sample has three groups. The first is the 39 reference papers that were still unscreened, which we call the \emph{declared targets}. The second is 100 papers drawn at random from those that had a decision in the initial screening, before the first citation search. The third is 111 papers drawn at random from the unscreened papers. Matching all 250 papers against the full Empl reference table later showed that the second group contains 11 more reference papers, so the sample holds 50 reference papers, and we report results for the 39 targets and for all 50. Reference papers make up 20\% of the sample by design, so the share of a list made up of reference papers in E3 cannot be compared with the E1 hit rates. Earlier decisions are cleared, and the LLM never sees which group a paper belongs to.

A \emph{condition} is a combination of model, reasoning setting and runtime. We run nine conditions with seven models. The Claude models run as Claude Code agents or through the Anthropic API, and the other models run through the Yandex API, with the identifiers and effort settings in Appendix~\ref{app:models} \citep{anthropiceffort}. All conditions share the papers and criteria, but they differ in some surrounding instructions, tool access and reasoning controls. For each condition we report how many of the 39 targets and of all 50 reference papers it keeps, the list length and its agreement with the Sonnet agent. To relate the results to model capability, we also use the \emph{target yield}, the share of the list made up of the 39 targets, and the Artificial Analysis Intelligence Index v4.3.2, an external score of general model performance \citep{aaindex}, which is available for all nine conditions (Appendix~\ref{app:screenstats}).

\paragraph{E4: repeated screening.}\label{exp:e4} We screened the same 250 papers five times with Haiku 5.5 at low effort and five times with Sonnet 5.5 at medium effort, both through the API, with the same prompt, configuration and engine revision. Haiku's first run is also its E3 condition, while the Sonnet repeats are separate from the Sonnet agent condition. Haiku leaves one paper unanswered in its first run, so five-way agreement uses 249 papers for Haiku and 250 for Sonnet. We report the spread of counts, Cohen's $\kappa$ for each pair of runs, Fleiss' $\kappa$ across all five and the share of papers that receive the same decision every time. The repeats reuse saved inputs and do not repeat the searches.

\paragraph{Prior knowledge.}\label{exp:prior} An LLM may know a review's included studies from its training data. We test this in two ways. First, we compare an older and a newer model on four reviews and ask whether the newer model gains more on the two reviews published after the older model's reported training window than on two earlier ones. Second, we ask models to recognize or recall the studies of each review, with and without naming the review. Appendix~\ref{app:exposure} gives the design and results.

\paragraph{Model usage.}\label{exp:costs} We report model usage in tokens rather than prices or times, which change with providers and conditions outside the tool. Screening the five reviews took 44,175 screening decisions. Token counts come from the Claude Code transcripts of the screening agents and the query-writing subagents and from the API logs, and are exact (Appendix~\ref{app:resources}).

\section{Results}
\label{sec:results}
\subsection{From retrieved papers to a reading list}
\begin{figure}[!ht]
\centering
\includegraphics[width=\linewidth]{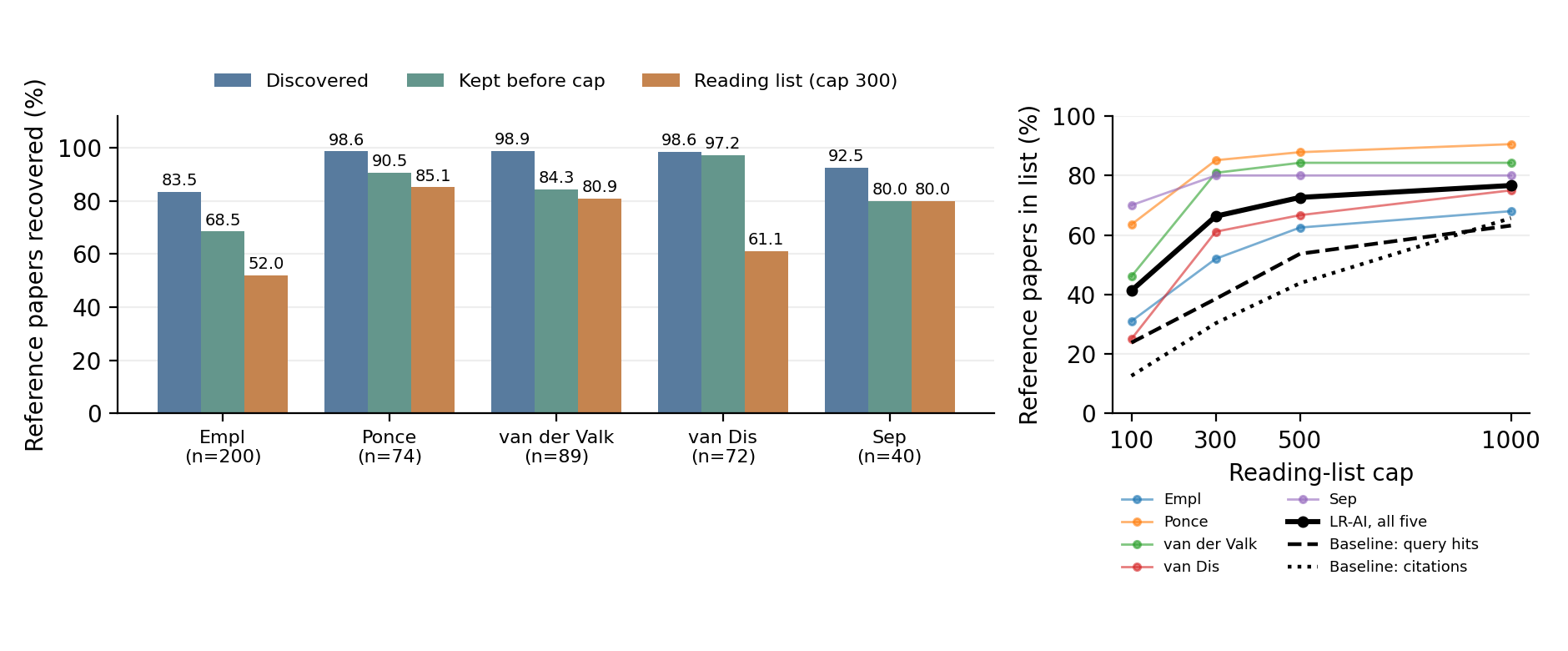}
\caption{\hyperref[exp:e1]{E1}---Reference recovery (Section~\ref{sec:experiment-details}). Left: three endpoints per review. Discovery alone overstates what enters a budgeted reading list. Right: share of each review's reference papers inside the reading list as the cap grows from 100 to 1,000, from the same rankings. Thin lines are single reviews, the thick line pools all five, and the dashed and dotted lines pool the search-only baselines (Section~\ref{exp:baseline}). Each thin line describes one recorded case. No between-review confidence interval is implied.}
\label{fig:recovery}
\end{figure}

Across the five cases, LR-AI finds 436/475 reference papers (91.8\%), keeps 381/475 before ranking (80.2\%) and places 315/475 in the capped reading lists (66.3\%, Table~\ref{tab:recovery} and Figure~\ref{fig:recovery}). The lists total 1,468 records. The 300-paper cap removes 66 otherwise kept reference papers. Shorter lists are unchanged. Without Empl, our development case, the reference papers number 275 and the figures are 269 found (97.8\%), 244 kept (88.7\%) and 211 listed (76.7\%). These pooled results describe the five recorded cases, not average performance on future reviews.

\begin{table}[!ht]
\caption{\hyperref[exp:e1]{E1}---Five-case recovery (Section~\ref{sec:experiment-details}). Uncapped includes all kept records. Capped uses links ranking with at most 300 records per review. Parenthesized percentages divide capped reference matches by the review's included-study count, $|R|$.}
\label{tab:recovery}
\centering\small
\begin{tabularx}{\linewidth}{@{}Yrrrrrr@{}}
\toprule
Case & $|R|$ & Found & Kept refs & Kept list & Listed refs & List size \\
\midrule
Empl & 200 & 167 & 137 & 1,300 & 104 (52.0\%) & 300 \\
Ponce & 74 & 73 & 67 & 819 & 63 (85.1\%) & 300 \\
van der Valk & 89 & 88 & 75 & 408 & 72 (80.9\%) & 300 \\
van Dis & 72 & 71 & 70 & 7,149 & 44 (61.1\%) & 300 \\
Sep & 40 & 37 & 32 & 268 & 32 (80.0\%) & 268 \\
\midrule
Total & 475 & 436 & 381 & 9,944 & 315 (66.3\%) & 1,468 \\
\bottomrule
\end{tabularx}
\end{table}

Van Dis has the largest uncapped list (7,149 papers). Its broad scope covers cognitive behavioral therapy across several anxiety disorders, PTSD and OCD, which may help explain why so many papers were kept.

Reference papers make up 11.9--34.7\% of the capped lists. This hit rate describes list composition, not precision, whereas recovery measures how many of the review's included studies survive.

Recovery depends on the cap (Figure~\ref{fig:recovery}, right). Pooled over the five reviews, caps of 100, 300, 500 and 1,000 place 196 (41.3\%), 315 (66.3\%), 345 (72.6\%) and 364 (76.6\%) reference papers in the list, against 381 (80.2\%) with no cap. The curves flatten at different points. Sep gains nothing beyond 300 because its list is shorter and van der Valk gains nothing beyond 500, while Empl and van Dis keep gaining up to 1,000.

The search-only baseline shows what screening and citation searching add (Figure~\ref{fig:recovery}, right). Ranked by query hits, it places 113, 183, 255 and 300 reference papers in caps of 100, 300, 500 and 1,000 (23.8, 38.5, 53.7 and 63.2\%), against 196, 315, 345 and 364 for LR-AI. Ranked primarily by citation count it places 60, 144, 208 and 312. Without a cap, its filtered search results hold 356 reference papers (74.9\%), against the 381 (80.2\%) that LR-AI keeps before ranking, but in candidate sets of 390 to 4,700 papers per review, far too long to read. LR-AI's main advantage is therefore ranking under a cap, not discovery: at a fixed reading workload it recovers more reference papers. The baseline also cannot reach papers found only through citations, which are 38 of the 167 reference papers Empl finds.

Table~\ref{tab:orders} gives the same caps for each review and for both ranking orders. The relevance order, which skips the parent count, places 195, 309, 340 and 369 reference papers in caps of 100, 300, 500 and 1,000, against 196, 315, 345 and 364 for the links order. The pooled totals differ by at most six reference papers at any cap, and neither order is better on every review. Relevance is ahead on van der Valk at 100 and on van Dis at 1,000, while links is ahead on Ponce and van Dis at 300.

\begin{table}[htbp]
\caption{\hyperref[exp:e1]{E1}---Reference papers inside the reading list at four caps, per review, for the links order and the relevance order (Section~\ref{sec:ranking}). Both orders rank the same kept papers.}
\label{tab:orders}
\centering\small
\begin{tabularx}{\linewidth}{@{}Yrrrrrrrrr@{}}
\toprule
 & & \multicolumn{4}{c}{Links order} & \multicolumn{4}{c}{Relevance order} \\
\cmidrule(lr){3-6}\cmidrule(l){7-10}
Case & $|R|$ & 100 & 300 & 500 & 1,000 & 100 & 300 & 500 & 1,000 \\
\midrule
Empl & 200 & 62 & 104 & 125 & 136 & 58 & 105 & 119 & 133 \\
Ponce & 74 & 47 & 63 & 65 & 67 & 48 & 60 & 65 & 67 \\
van der Valk & 89 & 41 & 72 & 75 & 75 & 47 & 71 & 75 & 75 \\
van Dis & 72 & 18 & 44 & 48 & 54 & 16 & 41 & 49 & 62 \\
Sep & 40 & 28 & 32 & 32 & 32 & 26 & 32 & 32 & 32 \\
\midrule
Total & 475 & 196 & 315 & 345 & 364 & 195 & 309 & 340 & 369 \\
\bottomrule
\end{tabularx}
\end{table}

\subsection{Stage-specific omissions and search profiles}
Before ranking, 39 reference papers are never found, 30 are screened out and 25 fail fixed rules (Table~\ref{tab:omissions}). The main bottleneck differs by review: screening dominates van der Valk's losses, the list cap dominates van Dis's, and Empl loses as many papers to search as to the cap. The citation-keyword rule removes three of the Sep references found only through citations.

Of the 436 found reference papers, 25 fail fixed rules, leaving 411 that reach the model. Screening keeps 381/411 (92.7\%). Whole-workflow retention is lower, 381/475, because it also counts papers lost before screening.

\begin{table}[htbp]
\caption{\hyperref[exp:e1]{E1}---Where reference papers leave the workflow (Section~\ref{sec:experiment-details}). The first four columns account for losses before ranking, where ``Other rule'' is a language filter. The final column counts kept papers subsequently placed below the reading limit.}
\label{tab:omissions}
\centering
\begin{tabularx}{\linewidth}{@{}Yrrrrr@{}}
\toprule
Case & Never found & Screened out & Keyword & Other rule & Below cap \\
\midrule
Empl & 33 & 14 & 16 & 0 & 33 \\
Ponce & 1 & 4 & 2 & 0 & 4 \\
van der Valk & 1 & 9 & 3 & 1 & 3 \\
van Dis & 1 & 1 & 0 & 0 & 26 \\
Sep & 3 & 2 & 3 & 0 & 0 \\
\midrule
Total & 39 & 30 & 24 & 1 & 66 \\
\bottomrule
\end{tabularx}
\end{table}

In the development runs, wider search does not necessarily improve the capped list (Table~\ref{tab:profiles}, Appendix~\ref{app:implementation}). Empl wide keeps 130 references before ranking versus standard's 114, but only 105 versus 108 at the 300-paper cap. Several settings change together and the wide profile has development history, so this comparison does not isolate the value of search breadth.

\subsection{Screening models}
Across nine conditions on the same 250 papers, models keep 14--28 of the 39 declared targets and 24--39 of all 50 reference matches, in lists of 63--117 papers (Table~\ref{tab:models}). Opus keeps 35 of the 50 reference papers in a list of 89, shorter than any other Claude condition, but does not keep the most references. Haiku-max keeps two more targets than Haiku-low in a list seven papers shorter, but one pair cannot establish a general benefit of more reasoning. Haiku-low leaves one non-reference record unanswered.

\begin{table}[htbp]
\caption{\hyperref[exp:e3]{E3}---Model comparison on the fixed 250-paper Empl sample (Section~\ref{sec:experiment-details}). Targets are the original 39 selected targets. Refs include all 50 known reference matches in the sample. $\kappa$ measures agreement with the Sonnet agent, using 249 records for the starred row and 250 otherwise.}
\label{tab:models}
\centering\small
\begin{tabularx}{\linewidth}{@{}Yrrrr@{}}
\toprule
Model and runtime & Targets / 39 & Refs / 50 & List & $\kappa$ \\
\midrule
Sonnet 5.5 agent & 25 & 36 & 100 & --- \\
Haiku 5.5 agent & 23 & 34 & 95 & 0.76 \\
Opus 5.5 API, default & 24 & 35 & 89 & 0.79 \\
Haiku 5.5 API, low* & 26 & 37 & 117 & 0.70 \\
Haiku 5.5 API, max & 28 & 39 & 110 & 0.70 \\
DeepSeek V4 Flash API & 26 & 37 & 116 & 0.69 \\
Qwen3.6 35B A3B API & 16 & 26 & 85 & 0.55 \\
gpt-oss-120b API & 20 & 31 & 90 & 0.53 \\
gpt-oss-20b API & 14 & 24 & 63 & 0.56 \\
\bottomrule
\end{tabularx}
\end{table}

The capability association depends on the reference group: rank correlation with yield is $\rho=0.90$ for the 39 selected targets but $\rho=0.42$ for all 50 reference matches. Without the two agent conditions, the 39-target correlation is $\rho=0.82$ ($p=0.036$), which does not pass the correction for three tested outcomes. Most conditions keep all 11 additional matches. Appendix~\ref{app:screenstats} gives the full comparisons.

\paragraph{Screening model in complete runs.}\label{res:screenmodel} The fixed sample understates how much the screening model can matter. Sep, van der Valk and van Dis were each run twice from the same queries and search results, once with Haiku 5.5 and once with Sonnet 5.5. The Sonnet runs are the E1 results (Table~\ref{tab:screenmodel}). Sonnet keeps one more reference paper on Sep, one more on van Dis and 26 more on van der Valk, and lists more on all three. On the fixed E3 sample, the same two models as agents differ by only two of 50 reference papers (Table~\ref{tab:models}). In a complete run, screening decisions also choose the citation frontier, so an exclusion removes the papers reachable only through it, and the two runs differ in what they find as well as in what they keep. Three reviews with one run each cannot show how large this effect is in general.

\begin{table}[htbp]
\caption{\hyperref[exp:e1]{E1}---Haiku 5.5 and Sonnet 5.5 screening of the same queries and search results. Included is the number of papers screened in (core or skim) before the 300-paper cap.}
\label{tab:screenmodel}
\centering\small
\begin{tabularx}{\linewidth}{@{}Yrlrrrr@{}}
\toprule
Review & $|R|$ & Model & Found & Kept refs & Listed refs & Included \\
\midrule
Sep & 40 & Haiku & 37 & 31 & 30 & 465 \\
 & & Sonnet & 37 & 32 & 32 & 268 \\
van der Valk & 89 & Haiku & 86 & 49 & 49 & 219 \\
 & & Sonnet & 88 & 75 & 72 & 408 \\
van Dis & 72 & Haiku & 71 & 69 & 34 & 8,593 \\
 & & Sonnet & 71 & 70 & 44 & 7,149 \\
\midrule
Total & 201 & Haiku & 194 & 149 & 113 & 9,277 \\
 & & Sonnet & 196 & 177 & 148 & 7,825 \\
\bottomrule
\end{tabularx}
\end{table}

\subsection{Repeated API screening}
Across five runs, Haiku-low keeps 25--27 targets and Sonnet-medium 29--33 (Table~\ref{tab:variation}, Appendix~\ref{app:repeated-details}). Mean pairwise agreement is $\kappa=0.79$ and $0.87$, respectively. Despite similar totals, only 77.9\% of Haiku's and 86.8\% of Sonnet's fully answered papers receive the same binary decision in every run.

These results assess screening stability on fixed inputs, not repeated discovery. Combining runs and comparing API screens with the agent are secondary analyses reported in Appendix~\ref{app:repeated-details}.

\subsection{Checks for possible prior knowledge}
The older Sonnet keeps 38 of 40 Ponce targets, even though its reported training window ends before the review appeared. Across four topics, the newer model gains no clear additional ranking advantage on later-published reviews relative to earlier-review controls, and naming reviews gives no consistent recognition or recall benefit. These checks provide no clear evidence of an advantage from recalling the reviews, but cannot rule out memorization (Appendix~\ref{app:exposure}).

\section{Discussion}
\label{sec:discussion}
Finding papers is only one part of building a useful reading list. LR-AI finds 436 of the 475 reference papers, but 381 survive filtering and screening, and 315 enter the capped lists. The main bottleneck differs by review: screening causes most losses in van der Valk, the list cap causes most in van Dis, and search and the cap share Empl's. Researchers therefore need to inspect losses across the workflow. Broader search or a stronger model alone cannot address every source of omission, and the 300-paper cap should be treated as a workload choice rather than a completeness guarantee. Future work could reduce screening losses with an additional label for uncertain papers, checked by a second model.

Model choice changes both recovery and the amount left to read. Repeated screens have substantial agreement ($\kappa=0.79$--$0.87$), yet 13--22\% of papers receive at least one different decision across five runs, so similar totals can hide changes in which papers survive. The capability comparison also depends on whether we count the 39 selected targets or all 50 reference matches, so the reference group and list size must be explicit.

Recovering a published review's included studies does not establish the eligibility of every paper on the list. Additional papers may be relevant, but we have not independently assessed them. LR-AI therefore produces candidates for human review. Full-text reading, final inclusion and synthesis remain with researchers. Code, data and reproducibility details are in Appendix~\ref{sec:reproducibility}.

\section{Limitations}
\label{sec:limitations}
\paragraph{Scope and reference labels.}
Five selected reviews, one per topic, cannot establish performance across disciplines. The LLM screens each paper from its title and abstract alone, without reading the full text, and published full-text inclusions can differ from such abstract-stage judgments. Matching errors or missing information affect recovery. Ponce's criteria are reconstructed, and the pilot sample has incomplete eligibility labels. We have not independently assessed additional kept papers, full-text eligibility, discovery of new eligible studies, quality appraisal or synthesis.

\paragraph{Development and comparisons.}
The E2 profiles and the E3 and E4 samples come from the Empl development case, whose first citation searches depended on earlier screening decisions. Search profiles change several settings together, and ranking was selected on development runs of the same review topics. These choices limit causal interpretation and require independent validation. We have no direct comparison with another complete discovery system or an active-learning screener such as ASReview \citep{asreview}. Our baseline ranks search results without LLM screening or citation searching, so it is a weak competitor by construction.

\paragraph{Query writing and live services.}
Each E1 result is one run with one sample of LLM-written queries, so part of the variation between reviews may come from the particular queries. Database contents and service availability changed between the development runs and the E1 runs, and Semantic Scholar was unavailable, so only OpenAlex and arXiv were searched. All E1 screening uses Sonnet 5.5. Three reviews were also screened with Haiku 5.5 on the same search results (Section~\ref{res:screenmodel}), which shows a clear difference in what is kept on one of them but rests on three reviews and one run each. E3 and E4 compare models on one fixed Empl sample.

\paragraph{Models and repeatability.}
Agent and API conditions differ in instructions, tools and reasoning controls, so model effects are not isolated. Five repetitions cover only two API conditions on one candidate set, and repeatability of full discovery under identical conditions is not assessed. Model ordering may change on other topics, and capability associations depend on the target group. Uncertainty intervals resample papers within the selected reviews, not new reviews.

\paragraph{Prior knowledge.}
Publication dates and reported training windows are imperfect indicators of prior exposure. Models also differ in capability and reasoning, and recognition and recall probes test only selected forms of knowledge. These checks cannot establish contamination-free evaluation or rule out memorization.

\paragraph{Resources and reproducibility.}
Some supplementary archives are incomplete, source-data licenses restrict redistribution, and live services can change. Saved-result analysis is therefore easier to reproduce than a new live run.

\section{Conclusion}
\label{sec:conclusion}
Across five recorded review cases, and starting from each review's protocol, with LLM-written queries, LR-AI finds 436/475 reference papers (91.8\%) and places 315 (66.3\%) in lists limited to 300 records per review. Tracing omissions separates search losses from keyword restrictions, screening decisions and the reading cutoff, so that configuration changes can target the stage that loses papers. Model choice changes list length and kept targets on fixed inputs, and by up to 26 reference papers in a complete run, repeated screens agree closely ($\kappa=0.79$--$0.87$), and prior-knowledge checks show no consistent additional advantage from recalling the reviews. These results present LR-AI as a practical, traceable route from a review topic to a manageable reading collection.

\subsubsection*{Broader impact statement}
Literature-discovery tools can make evidence easier to inspect, but omissions and unsupported inclusion judgments can distort research conclusions. Early selection errors can propagate through citation expansion and ranking. Source links, exclusion reasons and incomplete states should remain available for human verification. A reading list is not a completed systematic review or a substitute for domain expertise. Titles and abstracts supplied to external providers require appropriate handling, and redistribution must respect source-data licenses.

\section*{Acknowledgments}
This work was carried out at Rubetek AI as part of its collaboration with the Laboratory for Robotics and Artificial Intelligence at Innopolis University. The authors thank both organizations for their support.

\bibliography{main}
\bibliographystyle{tmlr}
\appendix

\section{Workflow settings}
\label{app:records}
\label{app:implementation}
Table~\ref{tab:parameters} lists the search settings of the two profiles. The parameter manifest of the development runs holds configuration and log fingerprints for them. The E1 runs have separate records.

\begin{table}[htbp]
\caption{Discovery profile settings. A query cap applies per query and database, not to the whole collection. Both profiles use ten seed and seven Boolean queries, one round of citation searching in both directions, batches of 25 papers and a 300-paper reading list.}
\label{tab:parameters}
\centering\small
\begin{tabularx}{\linewidth}{@{}Yrr@{}}
\toprule
Parameter & Standard & Wide \\
\midrule
Seed results per query & 20 & 30 \\
Database results per query and database & 100 & 3,000 \\
References per frontier paper & 200 & Uncapped \\
Citing papers per frontier paper & 50 & 200 \\
Frontier & All not excluded & Kept \\
Minimum parent links & 0 & 1 \\
Citation keyword rule & On & On \\
\bottomrule
\end{tabularx}
\end{table}

\begin{table}[htbp]
\caption{\hyperref[exp:e2]{E2}---Empl profile comparison (Section~\ref{sec:experiment-details}), with the same 200-paper reference denominator. The profiles alter several settings together. HIGH is the original authors' relevance grouping, distinct from LR-AI's core label.}
\label{tab:profiles}
\centering
\begin{tabularx}{\linewidth}{@{}Yrr@{}}
\toprule
Measure & Standard & Wide \\
\midrule
Found by search & 86 & 131 \\
Found after expansion & 145 & 168 \\
Kept references & 114 & 130 \\
Kept list size & 426 & 946 \\
Kept author-rated HIGH / 110 & 80 & 91 \\
References at budget 300 & 108 & 105 \\
\bottomrule
\end{tabularx}
\end{table}

\paragraph{Filters and keyword rules.} All runs set the minimum citation count to zero, keep papers without an abstract or with unknown language, and otherwise allow English only. There is no lower date bound. The upper dates are in Table~\ref{tab:cases}, and the E2 profiles also use 2024-01-31. Dates are compared at the precision available, so a missing day or month alone does not exclude a paper. Errata, editorials, retractions, paratexts, letters, peer reviews and supplementary materials are excluded. The E1 citation keyword rules are written by the query-writing step and saved in each run's configuration. Each has 5 to 14 terms, and a paper passes if it matches any of them. Empl uses \texttt{*twin*}, \texttt{digital replica*}, \texttt{virtual replica*}, \texttt{digital shadow*} and \texttt{digital counterpart*}, and Ponce uses \texttt{*microservice*}, \texttt{micro-service*}, \texttt{micro service*}, \texttt{consumer-driven contract*} and \texttt{chaos engineering}. The other three rules have 13 terms on hair cortisol and glucocorticoids (van der Valk), 14 on anxiety disorders, PTSD, obsessive-compulsive disorder and cognitive behavioral therapy (van Dis) and 8 on the object-in-context and object-recognition tasks (Sep). The E2 profiles instead use the earlier \texttt{*twin*} rule. All five E1 cases use the same screening prompt (normalized hash \texttt{a0f8532e089d}), which limits each reason to 12 words and each summary to 25.

\paragraph{Duplicate matching.} Exact title keys require at least 20 normalized characters. Fuzzy comparisons require at least 30 characters and a shared 20-character prefix, in addition to the similarity and numbering checks described in Section~\ref{sec:filters}. Shared-identifier matching is separate from these title checks.

\paragraph{Search passes.} All five E1 runs use a 3,000-result cap per query and database. OpenAlex and arXiv supply the database results, and citation searching uses OpenAlex. Semantic Scholar answered HTTP 403 to every unauthenticated request. The Empl seed queries returned only six papers, because the long natural-language queries match little in OpenAlex and arXiv, and the run went on from them without revision. The Empl citation search stopped halfway when the OpenAlex daily request budget ran out, and was restarted from the saved list with another key, after which all 823 citation-frontier papers were looked up. The development runs behind E2 keep the earlier settings. Empl's saved configurations contain 500, and its development report records a later 3,000-result pass that the logs preserve but the configuration does not. Failed requests and rate limits remain in the logs.

\paragraph{Runs and sampling.} The E3 sample uses random seed 7. Its 50-paper reference group comes from matching the sample's identifiers to the reference table of the development run, without changing the matching rules or the saved decisions. The Yandex-hosted API calls use temperature 0. Agent reasoning and sampling settings are not recorded.

\section{Models and software}
\label{app:models}
Table~\ref{tab:modelids} lists the requested model identifiers. A requested name does not reveal the exact version a provider served. The Claude API and repeated screens ran on 16--18 October 2026, and the E1 runs on 5 and 6 November 2026. All five E1 runs use engine revision \texttt{3ef185db4932} and links ranking \texttt{e3aaa7ad957a}. The Empl development runs behind E2 use \texttt{2bb36f66f99f} for revised screening and ranking and \texttt{77a0becf93c2} and \texttt{d76037d11ccd} for earlier stages, and the repeated API screens use \texttt{3dbcb0e61a7f}.

\begin{table}[htbp]
\caption{Requested model identifiers and reasoning settings. Missing settings are not filled in from current provider defaults.}
\label{tab:modelids}
\centering\small
\begin{tabularx}{\linewidth}{@{}YY Y@{}}
\toprule
Condition & Identifier & Recorded setting \\
\midrule
Sonnet agent & \texttt{claude-sonnet-5-5} & E1 screening of all five reviews, query writing and E3 screening, effort not recorded \\
Haiku agent & \texttt{claude-haiku-5-5} & E3 condition and the Haiku screens of Sep, van der Valk and van Dis, effort not recorded \\
Haiku API & \texttt{claude-haiku-5-5} & low or max in E3, low in E4 \\
Sonnet API & \texttt{claude-sonnet-5-5} & medium in E4 and prior-knowledge checks \\
Opus API & \texttt{claude-opus-5-5} & effort omitted, API default medium \\
Older Sonnet API & \texttt{claude-sonnet-4-5-20250929} & default, no extended thinking \\
DeepSeek API & \texttt{deepseek-v4-flash} & Yandex-hosted \\
Qwen API & \texttt{qwen3.6-35b-a3b} & Yandex-hosted \\
gpt-oss API & \texttt{gpt-oss-120b}, \texttt{gpt-oss-20b} & Yandex-hosted \\
\bottomrule
\end{tabularx}
\end{table}

\section{Prior-knowledge checks}
\label{app:exposure}
\paragraph{Design.} We compare Sonnet 4.5 (without extended thinking), whose reported training window ends in July 2025 \citep{sonnet45training}, with Sonnet 5.5 at medium effort. Ponce and Empl appeared online in August and September 2025, after that window. Van der Valk (online in November 2021) and Sep (online in July 2021) serve as controls. Publication dates are an imperfect proxy and do not prove absence from training data. Each topic uses 250 papers with 40, 39, 40 and 33 declared targets. The area under the ROC curve (AUC) is the probability that a randomly chosen target scores above a comparison paper, with half credit for ties. A score of 0.5 is chance and 1 is perfect separation. The score adds 0.002 for \core{} and 0.001 for \skim{} to the relevance value to break ties. A paired bootstrap over papers (2,000 resamples) compares the newer model's mean gain on the two later reviews with its mean gain on the two controls.

\begin{table}[htbp]
\caption{\hyperref[exp:prior]{Older and newer model} on four reviews (Section~\ref{sec:experiment-details}). AUC separates declared targets from the sampled comparison papers. It is not an eligibility AUC.}
\label{tab:exposure}
\centering\small
\begin{tabularx}{\linewidth}{@{}Yrrrrr@{}}
\toprule
Case & Targets & Old kept & New kept & Old AUC & New AUC \\
\midrule
Ponce (later publication) & 40 & 38 & 40 & 0.960 & 0.984 \\
Empl (later publication) & 39 & 31 & 33 & 0.656 & 0.701 \\
van der Valk (control) & 40 & 26 & 40 & 0.843 & 0.925 \\
Sep (control) & 33 & 31 & 32 & 0.922 & 0.966 \\
\bottomrule
\end{tabularx}
\end{table}

\paragraph{Results.} The newer model's AUC gains are 0.024, 0.045, 0.083 and 0.043, computed from unrounded values. Its mean gain on the two later reviews minus its mean gain on the controls is $-0.029$ (95\% interval $[-0.067, 0.012]$). The interval includes zero, so the newer model shows no clear extra advantage on the reviews published after the older model's reported training window. Two reviews per group give little information about variation across topics, and the interval covers only these four reviews. In a separate title probe, naming the review raises recognition AUC by 0.03 for Haiku (interval $[0.01, 0.05]$, positive on four reviews and $-0.06$ on Sep) and by 0.00 for Sonnet ($[-0.01, 0.02]$). In free recall, Haiku matches 12 included papers with the topic-only prompt and one with the named-review prompt, and Sonnet matches ten and nine.

\section{Additional statistics}
\label{app:resources}
\label{app:screenstats}
\label{app:recovery-details}
\label{app:repeated-details}
\paragraph{Token usage.} Table~\ref{tab:tokens} gives exact token counts for the E1 runs, counted once for each message in the transcripts of the screening agents, all Sonnet 5.5. The ten query-writing subagents (two per review, all Sonnet 5.5) used 60 ordinary input tokens, 439,852 cache-write and 1,199,610 cache-read tokens and wrote 30,734 output tokens. The Yandex-hosted API logs record all attempts, including failed ones: 10 DeepSeek attempts (77,986 input and 16,089 output tokens), 12 Qwen (85,283 and 104,252), 11 gpt-oss-120b (79,987 and 49,277) and 29 gpt-oss-20b (228,516 and 123,601).

\begin{table}[htbp]
\caption{\hyperref[exp:e1]{E1}---Tokens used by the screening agents of each E1 run, from their transcripts. Input is ordinary input. Cache write and cache read are cached prompt tokens. Empl has 210 transcripts for 209 batch files because one batch was screened twice. Van Dis has 1,324 transcripts for 1,305 batch files, because 19 batches were screened again after a usage-limit stop and one paper that a screener left out was screened alone.}
\label{tab:tokens}
\centering\small
\begin{tabularx}{\linewidth}{@{}Yrrrrr@{}}
\toprule
Review & Agents & Input & Cache write & Cache read & Output \\
\midrule
Empl & 210 & 1,186 & 3,889,335 & 4,872,996 & 679,515 \\
Ponce & 170 & 978 & 3,283,760 & 4,191,617 & 532,899 \\
van der Valk & 49 & 282 & 1,058,551 & 1,223,921 & 186,421 \\
van Dis & 1,324 & 7,534 & 24,331,048 & 32,663,257 & 4,439,514 \\
Sep & 42 & 244 & 930,466 & 983,224 & 145,304 \\
\midrule
Total & 1,795 & 10,224 & 33,493,160 & 43,935,015 & 5,983,653 \\
\bottomrule
\end{tabularx}
\end{table}

\paragraph{Capability scores.} For the nine conditions with a capability score, the Spearman rank correlation between score and target yield is $\rho=0.90$ (exact permutation $p=0.002$) on the 39 declared targets but $\rho=0.42$ on all 50 reference matches. Most conditions keep all 11 additional matches. The correlation is $\rho=0.88$ for agreement with Sonnet ($p=0.007$) and $\rho=0.59$ for targets kept ($p=0.098$). Without the two agent conditions, the target-yield correlation is $\rho=0.82$ ($p=0.036$), which does not pass the threshold of $0.05/3$ for three tested outcomes. Several conditions share a model family, so these associations do not show that more capable models produce more eligible lists.

\paragraph{Development-run update.} After re-screening with the current prompt, the Empl development run behind E2 keeps 130 reference papers in 946 records, against 127 in 1,027 before. This repairs the final labels but does not rerun the citation search. The E1 results come from a separate run.

\begin{table}[H]
\caption{\hyperref[exp:e4]{E4}---Five repeated screens per model on the Empl pilot (Section~\ref{sec:experiment-details}). SD is the sample standard deviation. Agreement uses 249 complete cases for Haiku and 250 for Sonnet.}
\label{tab:variation}
\centering
\begin{tabularx}{\linewidth}{@{}Yrr@{}}
\toprule
Measure & Haiku 5.5 API low & Sonnet 5.5 API medium \\
\midrule
Target counts & 26, 25, 26, 26, 27 & 33, 32, 29, 31, 31 \\
Mean targets (SD) & 26.0 (0.7) & 31.2 (1.5) \\
Mean list size (SD) & 111.2 (4.1) & 129.0 (3.5) \\
Target-yield range & 22.2--24.8\% & 22.8--26.6\% \\
Mean pairwise $\kappa$ (range) & 0.79 (0.73--0.86) & 0.87 (0.83--0.90) \\
Binary Fleiss' $\kappa$ & 0.79 & 0.87 \\
Unanimous binary decisions & 77.9\% & 86.8\% \\
Targets in union of five runs & 30 & 35 \\
Papers in union & 141 & 148 \\
\bottomrule
\end{tabularx}
\end{table}

\paragraph{Repeated screens.} Taking the union of the five repeated screens recovers more targets but gives a longer list. This was analyzed after the runs and is not a tested policy. Sonnet's API repeats agree with the Sonnet agent at about $\kappa=0.75$, below their agreement with each other.

\section{Code, data and AI assistance}
\label{sec:reproducibility}
\label{app:ai-assistance}
The LR-AI software is available at \url{https://github.com/Yazangthb/lr-ai}. The experiment records are separate. They contain the configurations and queries, paper records, discovery routes, screening inputs and decisions, per-reference omission tables, usage logs, the query-writing outputs and transcripts of the E1 runs, the screening agents' transcripts and analysis scripts, and \texttt{PARAMETER\_MANIFEST.json} identifies the configurations, file fingerprints and software versions of the development runs. The E1 runs have separate provenance records. They allow results to be recalculated from the saved answers. Repeating a run against live databases and models can give different results. Reference data follow their source terms. The Empl answer key has no identified redistribution license, so it is left out, with instructions to rebuild it from the authors' data using \texttt{build\_gold.py}. The other keys come from SYNERGY or the authors' replication package. We will release the experiment records of all experiments as a public archive, without the Empl answer key, and add its link in a later version. Until then, they are available from the authors on request.

\enlargethispage{2\baselineskip}
LLM assistance was used in preparing experimental code and manuscript text, and an AI image-generation tool was used to prepare Figure~\ref{fig:graphical-abstract}, whose stage labels and connections were checked against the software workflow. These uses are separate from the screening conditions evaluated in the study. The claims, analyses and source attributions remain the authors' responsibility.

\end{document}